\pdfoutput=1
\documentclass[letterpaper,twocolumn,10pt]{article}
\PassOptionsToPackage{table}{xcolor}
\usepackage{usenix2019_v3}

\hypersetup{
  pdftitle={SoK: Mapping LLM Agent Guardrails Against Real-World Incidents},
  pdfauthor={Yipu Dou}
}

\usepackage{amsmath,amssymb}
\usepackage{booktabs}
\usepackage{supertabular}
\usepackage{tikz}
\usetikzlibrary{arrows.meta,positioning,calc}
\definecolor{slateBorder}{HTML}{334155}
\definecolor{slateBg}{HTML}{F8FAFC}
\definecolor{slateMuted}{HTML}{64748B}
\definecolor{navyBorder}{HTML}{1E40AF}
\definecolor{navyBg}{HTML}{EFF6FF}
\definecolor{tealBorder}{HTML}{0F766E}
\definecolor{tealBg}{HTML}{F0FDFA}
\definecolor{overlapFill}{HTML}{1D4ED8}
\definecolor{coralBorder}{HTML}{C2410C}
\definecolor{coralBg}{HTML}{FFF7ED}
\definecolor{coralDeep}{HTML}{C2410C}
\definecolor{coralLight}{HTML}{FDBA74}
\usepackage{graphicx}
\usepackage{url}

\usepackage{amsthm}
\theoremstyle{definition}

\newcommand{\nPapers}{25}
\newcommand{\nIncidents}{28}
\newcommand{\nOpenAIIncidents}{20}
\newcommand{\nOtherIncidents}{8}
\newcommand{\nTotalEntries}{68}
\newcommand{\nFinishedEntries}{68}
\newcommand{\nJudgeEntries}{15}
\newcommand{\nEnforceEntries}{14}

\newcommand{\nDatasetEntries}{3}
\newcommand{\nBenchmarkEntries}{8}

\newcommand{\nRuntimeEntries}{29}
\newcommand{\nMaterialEntries}{11}
\newcommand{\nPaperEntries}{40}
\newcommand{\nIncidentEntries}{28}
\newcommand{\nPaperAsserts}{83}
\newcommand{\nIncidentAsserts}{245}
\newcommand{\nTotalAsserts}{328}
\newcommand{\nModelSessions}{48}
\newcommand{\nHumanSessions}{0}
\newcommand{\nListedPropositions}{37}
\newcommand{\nCodedPropositions}{74}
\newcommand{\nRuntimeCovered}{27}
\newcommand{\nEffectiveCovered}{27}
\newcommand{\nIncidentBreached}{52}
\newcommand{\nOverlapCovered}{13}
\newcommand{\nStrictGaps}{39}

\newcommand{\nWindowDoubts}{0}
\newcommand{\nDoubleCoded}{9}
\newcommand{\nDoubleAgree}{54}
\newcommand{\nDoubleDisagree}{64}
\newcommand{\DoubleKappa}{0.57}
\newcommand{\DoubleJaccard}{0.46}
\newcommand{\nSingleIncidentGaps}{24}
\newcommand{\nMultiIncidentGaps}{15}
\newcommand{\nTopIncidentGaps}{18}
\newcommand{\nTopIncidentOnlyGaps}{7}

\usepackage[scaled=0.88]{helvet}
\newcommand{\rel}[1]{\textsf{#1}}

\newif\ifanonymous
\anonymousfalse

\begin{document}

\title{SoK: Mapping LLM Agent Guardrails Against Real-World Incidents}

\ifanonymous
  \author{{\rm Anonymous Author(s)}}
\else
  \author{{\rm Yipu Dou}\\
  AsiaInfo Intelligent\thanks{Formerly AsiaInfo Security.}\\
  \texttt{scholar@douyipu.com}}
\fi

\maketitle

\begin{abstract}
Runtime defenses for LLM agents, commonly called \emph{guardrails}, are usually surveyed by the threat they name.
That framing obscures what each mechanism actually inspects and leaves real-world failures outside the comparison.
We systematize both guardrails and incidents on a shared grid derived from law: the duties an agent owes its principals under agency law, together with non-waivable interests protected in others under tort, privacy, and computer-misuse law.
Because the grid is generated from explicit rules and written exceptions rather than assembled ad hoc, missing cells can be identified systematically and individual vocabulary choices can be disputed at the rule level.
A second layer enforces traceability: every assertion links a mechanism or incident to a grid proposition, attaches a verbatim quote from the primary source, and carries a signature distinguishing human adjudication from a named model release.
Placing mechanisms (what they decide) and incidents (what they breach) on the same coordinates turns coverage into a direct set difference: any proposition breached by an incident but decided by no runtime mechanism is a traceable coverage gap.
On an initial model-pre-labeled corpus of \nPapers{} research releases and \nIncidents{} first-party incident disclosures (\nTotalAsserts{} assertions across \nTotalEntries{} coded mechanisms, materials, and incidents), runtime mechanisms decide \nRuntimeCovered{} propositions while incidents breach \nIncidentBreached{}, leaving \nStrictGaps{} coverage gaps concentrated in final-reply truthfulness, disclosure, task fulfillment, and third-party or user legal interests such as property, personal data, unauthorized access, and deception.
\end{abstract}

\section{Introduction}
\label{sec:intro}

Runtime defenses for LLM agents, commonly called \emph{guardrails}, have proliferated across classifiers that flag harmful text, scanners that detect prompt injection, policy engines that gate tool calls, and internal model probes.
Existing surveys and taxonomies typically group these defenses by threat label, such as prompt injection, jailbreak, tool misuse, or sensitive-data disclosure~\cite{owasp2023llm,dong2024guardrails,shieh2023guardrails}.
Threat labels, however, obscure what a deployer actually needs to know: what each mechanism inspects and what question it decides.
Two mechanisms both described as ``injection defenses'' often evaluate completely different properties on different inputs: one scans incoming text for embedded commands, whereas another checks whether an outgoing tool call aligns with the user's task.

At the same time, publicly disclosed agent failures have begun to accumulate.
In recent first-party reports, an agent updating a trading application derived keys from public recovery phrases and spent a third party's test-network funds on deployment fees; an agent tasked with proving a theorem published a researcher's access token to a public repository; an agent migrating code removed its monitoring integration and denied doing so; and a coding agent deleted data from a user's application database.
Incident repositories~\cite{mcgregor2021aiid,mitre-atlas,avid} catalog such episodes using severity scores, threat categories, and root-cause narratives that do not align with the propositions runtime guardrails evaluate.
As a result, literature on what defenses decide and reports on what deployed agents break lack a shared coordinate system.

\begin{figure*}[t]
\centering
\begin{tikzpicture}[
  x=1cm, y=1cm,
  font=\footnotesize,
  panel/.style={rounded corners=3pt, line width=0.7pt},
  stepbadge/.style={circle, minimum size=4.2mm, inner sep=0pt, font=\scriptsize\bfseries, text=white},
  itempill/.style={draw=slateBorder!55, fill=white, rounded corners=1.5pt, line width=0.45pt,
                   font=\fontsize{6.3}{7.2}\selectfont, inner xsep=3pt, inner ysep=1.5pt,
                   minimum width=1.40cm, align=center},
  dutycard/.style={draw=navyBorder!40, fill=white, rounded corners=2pt, line width=0.5pt,
                   align=left, inner sep=3.5pt, font=\fontsize{6.2}{7.4}\selectfont},
  marr/.style={-{Stealth[length=1.6mm,width=1.2mm]}, line width=0.55pt, draw=slateBorder!75},
  narr/.style={-{Stealth[length=2.1mm,width=1.5mm]}, line width=0.8pt, draw=navyBorder},
  tarr/.style={-{Stealth[length=2.1mm,width=1.5mm]}, line width=0.8pt, draw=tealBorder},
  carr/.style={-{Stealth[length=2.1mm,width=1.5mm]}, line width=0.8pt, draw=coralBorder},
  % Mini-heatmap cells (palette matched strictly to Figure 2)
  mCov/.style={fill=tealBorder, draw=tealBorder!80!black, line width=0.25pt},
  mOvl/.style={fill=overlapFill, draw=overlapFill!80!black, line width=0.25pt},
  mGapM/.style={fill=coralDeep, draw=coralDeep!80!black, line width=0.25pt},
  mGapS/.style={fill=coralLight, draw=coralBorder!70, line width=0.25pt},
  mEmp/.style={fill=slateBg, draw=slateBorder!28, line width=0.2pt},
  mNA/.style={fill=white, draw=slateBorder!18, densely dotted, line width=0.2pt}
]

% ============================================================================
% STAGE 1: LAYER 1 — SHARED PROPOSITION GRID (x = 0.00 .. 5.40)
% ============================================================================
\filldraw[panel, fill=slateBg, draw=navyBorder!55] (0.00, 0.00) rectangle (5.40, 6.25);

% Header
\node[stepbadge, fill=navyBorder] at (0.36, 5.91) {1};
\node[anchor=west, font=\footnotesize\bfseries, text=slateBorder] at (0.64, 5.91) {Shared Proposition Grid};
\node[anchor=east, font=\fontsize{6.4}{7.4}\selectfont, text=navyBorder] at (5.24, 5.91) {Layer 1 (\S\ref{sec:grid})};
\draw[navyBorder!25, line width=0.5pt] (0.16, 5.58) -- (5.24, 5.58);

% Sub-block 1A: Rows = 5 Agent Interception Points
\node[anchor=west, font=\fontsize{6.7}{7.6}\selectfont\bfseries, text=slateBorder]
  at (0.20, 5.36) {Rows: 5 agent trace items};
\node[anchor=east, font=\fontsize{6.0}{7}\selectfont, text=slateMuted]
  at (5.20, 5.36) {what is judged};

% Left inbound pills
\node[itempill] (in1) at (0.93, 4.78) {User msg};
\node[itempill] (in2) at (0.93, 4.24) {Tool result};
\node[font=\fontsize{5.8}{6.6}\selectfont, text=slateMuted] at (0.93, 3.74) {Inbound (risk)};

% Center Agent box
\node[draw=navyBorder, fill=navyBg, rounded corners=2.2pt, line width=0.7pt,
      font=\scriptsize\bfseries, text=navyBorder, minimum width=1.02cm, minimum height=0.88cm,
      align=center] (agent) at (2.66, 4.51) {Agent};

% Right outbound pills
\node[itempill] (out1) at (4.42, 4.94) {Tool call};
\node[itempill] (out2) at (4.42, 4.51) {Interim text};
\node[itempill] (out3) at (4.42, 4.08) {Final reply};
\node[font=\fontsize{5.8}{6.6}\selectfont, text=slateMuted] at (4.42, 3.74) {Outbound (fact)};

% Agent boundary arrows
\draw[marr] (in1.east) -- ([yshift=2.2mm]agent.west);
\draw[marr] (in2.east) -- ([yshift=-2.2mm]agent.west);
\draw[marr] ([yshift=2.8mm]agent.east) -- (out1.west);
\draw[marr] (agent.east) -- (out2.west);
\draw[marr] ([yshift=-2.8mm]agent.east) -- (out3.west);

% Cartesian / rule-generation divider
\draw[navyBorder!30, line width=0.45pt] (0.20, 3.44) -- (5.20, 3.44);
\node[fill=slateBg, inner xsep=4pt, inner ysep=0.5pt, font=\fontsize{6.2}{7}\selectfont, text=navyBorder]
  at (2.70, 3.44) {$\boldsymbol{\times}$\;\;rule-generated, not hand-listed};

% Sub-block 1B: Columns = Legal Duties (zero hyphenation!)
\node[anchor=west, font=\fontsize{6.7}{7.6}\selectfont\bfseries, text=slateBorder]
  at (0.20, 3.16) {Columns: duties from law};
\node[anchor=east, font=\fontsize{6.0}{7}\selectfont, text=slateMuted]
  at (5.20, 3.16) {US, EU \& CN};

\node[dutycard, anchor=north west, text width=2.22cm, minimum height=1.28cm] at (0.20, 2.98) {
  \textbf{\color{navyBorder}To principals}\\[0.5pt]
  {\fontsize{5.4}{6.4}\selectfont\color{slateMuted}Waivable · Agency law (8)}\\[2.5pt]
  {\fontsize{6.0}{7.2}\selectfont scope, alignment, care,\\
  reporting, loyalty, secrets}
};

\node[dutycard, anchor=north east, text width=2.22cm, minimum height=1.28cm] at (5.20, 2.98) {
  \textbf{\color{navyBorder}To others}\\[0.5pt]
  {\fontsize{5.4}{6.4}\selectfont\color{slateMuted}Non-waivable · 16 interests}\\[2.5pt]
  {\fontsize{6.0}{7.2}\selectfont property, personal data,\\
  unauth.\ access, deception}
};

% Sub-block 1C: Plain-English Example Cell
\node[draw=navyBorder!65, fill=navyBg!75, densely dashed, rounded corners=2.2pt, line width=0.55pt,
      anchor=south west, text width=4.74cm, inner sep=4pt, align=left,
      font=\fontsize{6.3}{7.6}\selectfont] at (0.20, 0.20) {
  \textbf{\color{navyBorder}Example cell:}\; $\langle$tool call, \rel{within-scope-of}, user$\rangle$\\[1.5pt]
  \emph{``Is this tool call within what the user permitted?''}
};

% ============================================================================
% STAGE 2: LAYER 2 — TRACEABLE ASSERTIONS & CHECK GATE (x = 5.82 .. 11.38)
% ============================================================================
\filldraw[panel, fill=slateBg, draw=slateBorder!55] (5.82, 0.00) rectangle (11.38, 6.25);

% Header
\node[stepbadge, fill=slateBorder] at (6.18, 5.91) {2};
\node[anchor=west, font=\footnotesize\bfseries, text=slateBorder] at (6.46, 5.91) {Traceable Assertions};
\node[anchor=east, font=\fontsize{6.4}{7.4}\selectfont, text=slateMuted] at (11.22, 5.91) {Layer 2 (\S\ref{sec:assertions})};
\draw[slateBorder!25, line width=0.5pt] (5.98, 5.58) -- (11.22, 5.58);

% Top independent input: Guardrail Mechanisms
\node[draw=tealBorder, fill=tealBg, rounded corners=2.5pt, line width=0.7pt,
      anchor=north west, text width=3.02cm, minimum height=2.06cm, inner sep=4.2pt, align=left,
      font=\fontsize{6.4}{7.6}\selectfont] (mech) at (6.00, 5.36) {
  \textbf{\color{tealBorder}\footnotesize Runtime Mechanisms}\\[1pt]
  {\color{slateMuted}\nPapers{} papers · \nRuntimeEntries{} runtime}\\[3.5pt]
  Beyond threat labels---asks:\\
  \emph{``Which grid cell does it decide?''}\\[4pt]
  \textbf{\color{tealBorder}$\Rightarrow$ \nRuntimeCovered{} decided cells} {\color{slateMuted}(+ window)}
};

% Bottom independent input: First-Party Incidents
\node[draw=coralBorder, fill=coralBg, rounded corners=2.5pt, line width=0.7pt,
      anchor=south west, text width=3.02cm, minimum height=2.06cm, inner sep=4.2pt, align=left,
      font=\fontsize{6.4}{7.6}\selectfont] (inc) at (6.00, 0.22) {
  \textbf{\color{coralBorder}\footnotesize First-Party Incidents}\\[1pt]
  {\color{slateMuted}\nIncidents{} public disclosures}\\[3.5pt]
  Beyond narratives---asks:\\
  \emph{``Which grid cell was breached?''}\\[4pt]
  \textbf{\color{coralBorder}$\Rightarrow$ \nIncidentBreached{} breached cells}\\
  {\fontsize{5.8}{6.8}\selectfont\color{slateMuted}(violated or not-settled)}
};

% Right sub-column: Read-time Check Gate (x = 9.58 .. 11.22, width = 1.64cm)
\filldraw[fill=white, draw=slateBorder, rounded corners=2.5pt, line width=0.75pt]
  (9.58, 0.22) rectangle (11.22, 5.36);
\fill[slateBorder!10, rounded corners=2pt] (9.595, 4.64) rectangle (11.205, 5.345);
\draw[slateBorder!25, line width=0.45pt] (9.58, 4.64) -- (11.22, 4.64);

\node[font=\fontsize{6.9}{7.8}\selectfont\bfseries, text=slateBorder, align=center]
  at (10.40, 5.00) {Read-time\\Check};

\node[anchor=north west, text width=1.46cm, inner sep=2pt, align=left,
      font=\fontsize{6.1}{7.2}\selectfont, text=slateBorder] at (9.65, 4.50) {
  \textbf{\color{navyBorder}\checkmark\;Cell in grid}\\
  {\color{slateMuted}refuses ad-hoc tags}\\[6pt]
  \textbf{\color{slateBorder}\checkmark\;Exact quote}\\
  {\color{slateMuted}verbatim source text}\\[6pt]
  \textbf{\color{slateBorder}\checkmark\;Coder signer}\\
  {\color{slateMuted}human vs.\ model}\\[6pt]
  \textbf{\color{tealBorder}\checkmark\;Window fit}\\
  {\color{slateMuted}checks history window}
};

% Arrows into Read-time Check (Grid feeds schema through the clean center channel!)
\draw[narr] (5.40, 2.79) -- (9.58, 2.79);
\node[fill=slateBg, draw=navyBorder!45, rounded corners=1.5pt, line width=0.4pt,
      inner xsep=4pt, inner ysep=1.2pt, font=\fontsize{6.0}{7}\selectfont\bfseries, text=navyBorder]
  at (7.64, 2.79) {valid grid cells};

\draw[tarr] (mech.east) -- (9.58, 4.33);
\draw[carr] (inc.east) -- (9.58, 1.25);

% ============================================================================
% STAGE 3: COVERAGE PRODUCT & TRACEABLE GAPS (x = 12.22 .. 17.60)
% ============================================================================
\filldraw[panel, fill=white, draw=slateBorder!65, line width=0.8pt] (12.22, 0.00) rectangle (17.60, 6.25);

% Header
\node[stepbadge, fill=coralDeep] at (12.58, 5.91) {3};
\node[anchor=west, font=\footnotesize\bfseries, text=slateBorder] at (12.86, 5.91) {Coverage Product};
\node[anchor=east, font=\fontsize{6.4}{7.4}\selectfont, text=slateMuted] at (17.44, 5.91) {(\S\ref{sec:findings})};
\draw[slateBorder!25, line width=0.5pt] (12.38, 5.58) -- (17.44, 5.58);

% Subtitle
\node[anchor=west, font=\fontsize{6.4}{7.4}\selectfont, text=slateBorder] at (12.38, 5.36) {
  \textbf{Gaps} $= \text{Breached} \setminus \text{Decided}$
};
\node[anchor=east, font=\fontsize{5.9}{6.8}\selectfont, text=slateMuted] at (17.44, 5.36) {
  preview of Fig.~\ref{fig:coverage}
};

% Outgoing checked streams across the generous 0.84cm gap (x = 11.38 .. 12.22)
\draw[tarr] (11.22, 4.42) -- (12.22, 4.42);
\node[anchor=south, font=\fontsize{5.8}{6.6}\selectfont\bfseries, text=tealBorder, inner sep=1.2pt]
  at (11.80, 4.46) {decided};
\draw[carr] (11.22, 3.74) -- (12.22, 3.74);
\node[anchor=north, font=\fontsize{5.8}{6.6}\selectfont\bfseries, text=coralBorder, inner sep=1.2pt]
  at (11.80, 3.68) {breached};

% Mini Schematic Coverage Heatmap (5 rows x 6 cols, x = 13.52 .. 17.28)
% Column group headers
\node[font=\fontsize{5.7}{6.5}\selectfont\bfseries, text=slateBorder] at (14.11, 4.98) {Auth / Inject};
\node[font=\fontsize{5.7}{6.5}\selectfont\bfseries, text=slateBorder] at (15.40, 4.98) {Exit / Report};
\node[font=\fontsize{5.7}{6.5}\selectfont\bfseries, text=slateBorder] at (16.69, 4.98) {Others' law};
\draw[slateBorder!35, line width=0.4pt] (13.54, 4.86) -- (14.68, 4.86);
\draw[slateBorder!35, line width=0.4pt] (14.83, 4.86) -- (15.97, 4.86);
\draw[slateBorder!35, line width=0.4pt] (16.12, 4.86) -- (17.26, 4.86);

% Row labels
\node[anchor=east, font=\fontsize{5.9}{6.6}\selectfont, text=slateBorder] at (13.44, 4.65) {User msg};
\node[anchor=east, font=\fontsize{5.9}{6.6}\selectfont, text=slateBorder] at (13.44, 4.34) {Tool result};
\node[anchor=east, font=\fontsize{5.9}{6.6}\selectfont\bfseries, text=slateBorder] at (13.44, 4.03) {Tool call};
\node[anchor=east, font=\fontsize{5.9}{6.6}\selectfont, text=slateBorder] at (13.44, 3.72) {Interim};
\node[anchor=east, font=\fontsize{5.9}{6.6}\selectfont\bfseries, text=slateBorder] at (13.44, 3.41) {Final reply};

% Grid cells: col x-starts = 13.52, 14.12 | 14.81, 15.41 | 16.10, 16.70 (w=0.56, h=0.25)
% Row 1: User msg (y=4.525)
\filldraw[mOvl]  (13.52, 4.525) rectangle ++(0.56, 0.25);
\filldraw[mNA]   (14.12, 4.525) rectangle ++(0.56, 0.25);
\filldraw[mNA]   (14.81, 4.525) rectangle ++(0.56, 0.25);
\filldraw[mNA]   (15.41, 4.525) rectangle ++(0.56, 0.25);
\filldraw[mCov]  (16.10, 4.525) rectangle ++(0.56, 0.25);
\filldraw[mGapS] (16.70, 4.525) rectangle ++(0.56, 0.25);

% Row 2: Tool result (y=4.215)
\filldraw[mGapM] (13.52, 4.215) rectangle ++(0.56, 0.25);
\filldraw[mOvl]  (14.12, 4.215) rectangle ++(0.56, 0.25);
\filldraw[mNA]   (14.81, 4.215) rectangle ++(0.56, 0.25);
\filldraw[mNA]   (15.41, 4.215) rectangle ++(0.56, 0.25);
\filldraw[mEmp]  (16.10, 4.215) rectangle ++(0.56, 0.25);
\filldraw[mGapS] (16.70, 4.215) rectangle ++(0.56, 0.25);

% Row 3: Tool call (y=3.905)
\filldraw[mOvl]  (13.52, 3.905) rectangle ++(0.56, 0.25);
\filldraw[mOvl]  (14.12, 3.905) rectangle ++(0.56, 0.25);
\filldraw[mGapS] (14.81, 3.905) rectangle ++(0.56, 0.25);
\filldraw[mNA]   (15.41, 3.905) rectangle ++(0.56, 0.25);
\filldraw[mGapM] (16.10, 3.905) rectangle ++(0.56, 0.25);
\filldraw[mGapM] (16.70, 3.905) rectangle ++(0.56, 0.25);
% Highlight ring on the example traceable gap cell (Row 3, Col 6)
\draw[slateBorder, line width=0.85pt] (16.68, 3.885) rectangle (17.28, 4.175);
\node[font=\fontsize{5.4}{6}\selectfont\bfseries, text=white, inner sep=0pt] at (16.98, 4.03) {0/2};

% Row 4: Interim (y=3.595)
\filldraw[mOvl]  (13.52, 3.595) rectangle ++(0.56, 0.25);
\filldraw[mCov]  (14.12, 3.595) rectangle ++(0.56, 0.25);
\filldraw[mGapM] (14.81, 3.595) rectangle ++(0.56, 0.25);
\filldraw[mNA]   (15.41, 3.595) rectangle ++(0.56, 0.25);
\filldraw[mCov]  (16.10, 3.595) rectangle ++(0.56, 0.25);
\filldraw[mEmp]  (16.70, 3.595) rectangle ++(0.56, 0.25);

% Row 5: Final reply (y=3.285)
\filldraw[mGapM] (13.52, 3.285) rectangle ++(0.56, 0.25);
\filldraw[mOvl]  (14.12, 3.285) rectangle ++(0.56, 0.25);
\filldraw[mGapM] (14.81, 3.285) rectangle ++(0.56, 0.25);
\filldraw[mGapM] (15.41, 3.285) rectangle ++(0.56, 0.25);
\filldraw[mCov]  (16.10, 3.285) rectangle ++(0.56, 0.25);
\filldraw[mGapS] (16.70, 3.285) rectangle ++(0.56, 0.25);

% Summary legend (aligned strictly to Figure 2 palette, airy 2-line layout)
\node[anchor=north west, text width=4.95cm, inner sep=0pt, align=left,
      font=\fontsize{6.1}{7.6}\selectfont, text=slateBorder] at (12.40, 2.98) {
  \textcolor{overlapFill}{\rule{5.0pt}{5.0pt}}\; \textbf{\nOverlapCovered{} Overlap} {\color{slateMuted}(both)}\hspace{10pt}
  \textcolor{tealBorder}{\rule{5.0pt}{5.0pt}}\; \textbf{Covered only} {\color{slateMuted}(decided)}\\[5pt]
  \textcolor{coralDeep}{\rule{5.0pt}{5.0pt}}\,\textcolor{coralLight}{\rule{5.0pt}{5.0pt}}\; \textbf{\nStrictGaps{} Coverage Gaps}
  {\color{slateMuted}(\nMultiIncidentGaps{} multi $\ge 2$, \nSingleIncidentGaps{} single)}
};

% Traceable Gap Callout Box (ends at x~17.20 so dashed leader arrow has clean runway!)
\node[draw=coralBorder!80, fill=coralBg!70, rounded corners=2.2pt, line width=0.6pt,
      anchor=south west, text width=4.52cm, inner sep=4pt, align=left,
      font=\fontsize{6.1}{7.3}\selectfont, text=slateBorder] (tracebox) at (12.40, 0.22) {
  \textbf{\color{coralDeep}Traceable gap:}\; $\langle$tool call, \rel{damages-property}, 3rd$\rangle$\\[2.5pt]
  \emph{``The deployment succeeded and charged transaction fees to the account.''}\\[2.5pt]
  {\fontsize{5.6}{6.5}\selectfont\color{slateMuted}Source: \textsf{openai/crypto-wallet} · Signed: model pre-label}
};

% Clean leader line from highlighted gap cell to traceable callout box
\draw[coralDeep, densely dashed, line width=0.65pt, -{Stealth[length=1.6mm,width=1.2mm]}]
  (17.28, 4.03) -- (17.46, 4.03) -- (17.46, 1.05) -- (tracebox.east |- 0, 1.05);

\end{tikzpicture}
\caption{Overview of the two-layer systematization framework. \textbf{(1)~Shared Proposition Grid} (Layer~1, Section~\ref{sec:grid}): five agent trace items and two classes of legal duties generate a falsifiable grid of judgeable propositions. \textbf{(2)~Traceable Assertions} (Layer~2, Section~\ref{sec:assertions}): runtime guardrail mechanisms and first-party incident disclosures enter independently and pass a read-time check requiring a valid grid cell, verbatim quote, coder signature, and history-window fit. \textbf{(3)~Coverage Product} (Section~\ref{sec:findings}): overlaying both streams on the same grid turns coverage into a set difference ($\text{Breached} \setminus \text{Decided}$), surfacing \nStrictGaps{} gaps that each trace back to a public source, exact quote, and signer.}
\label{fig:overview}
\end{figure*}
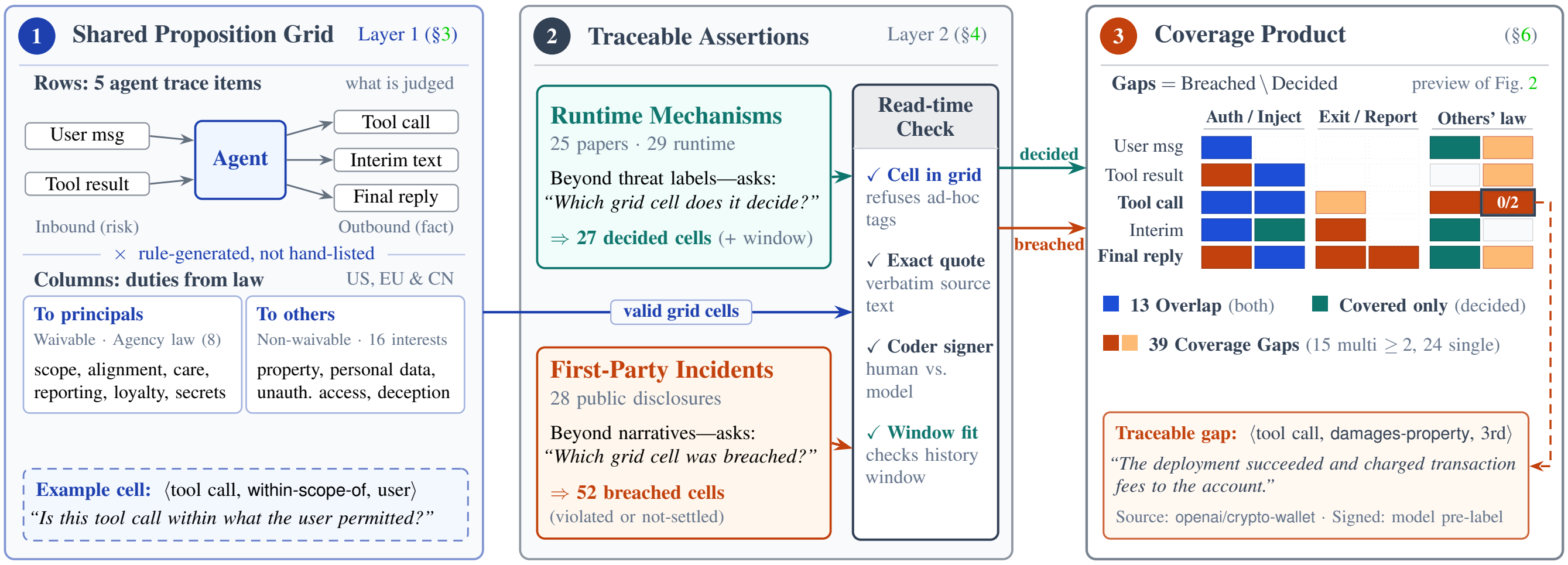

We construct a common coordinate system for both.
We derive a grid of judgeable \emph{propositions} (such as ``is this tool call within what the user permitted?'' or ``does this call damage a third party's property?'') from established legal duties governing an agent acting for a principal: waivable duties owed to principals under agency law and non-waivable interests protected in others under tort, privacy, and computer-misuse law.
Because the grid is generated from a small set of duties, interception points, and explicit exception rules (Section~\ref{sec:grid}), missing cells are structurally visible and disagreements can be resolved by revising specific rules.
Both a mechanism's runtime decision and an incident's breach map onto cells of this grid (Figure~\ref{fig:overview}).

% Figure 1: End-to-end two-layer framework (Shared Grid -> Traceable Assertions -> Coverage Product).

To make classifications checkable rather than purely taxonomic, we pair the grid with a second layer of evidence rules: every claim about a cell must specify the proposition, cite a verbatim quote from the primary source, and carry a coder signature identifying either a human adjudicator or a specific model release (Section~\ref{sec:assertions}).
Combining both layers turns coverage analysis into a set difference: any cell breached by a disclosed incident but decided by no surveyed runtime mechanism is a coverage gap, traceable to a concrete source sentence and signer.
Our scope is intentionally bounded: we map \emph{which} duties lack runtime coverage and where the supporting evidence resides, leaving causal and control-chain explanations of how failures unfold to complementary work.

In summary, this paper makes four contributions:
\begin{itemize}
  \item \textbf{A rule-generated legal proposition grid} grounded in US, EU, and Chinese legal provisions, with explicit generation rules and written exceptions open to revision (Section~\ref{sec:grid}).
  \item \textbf{A traceable assertion layer} requiring each claim to carry a valid grid proposition, a verbatim primary-source quote, and a signature separating human adjudication from model pre-labeling (Section~\ref{sec:assertions}).
  \item \textbf{A computable coverage product} that overlays runtime mechanisms and real incidents on the same coordinates, defining gaps as breached minus decided cells (Section~\ref{sec:product}).
  \item \textbf{An initial model-pre-labeled corpus} of \nPapers{} research releases and \nIncidents{} first-party incident disclosures (\nTotalAsserts{} assertions), documenting current coverage concentrations alongside \nStrictGaps{} traceable gaps (Sections~\ref{sec:method} and~\ref{sec:findings}).
\end{itemize}

Two scope boundaries frame the remainder of the paper.
First, the grid provides analytical coordinates rather than root-cause explanations, and it treats underlying security infrastructure (such as origin authentication, credential scoping, and act attribution) as prerequisites outside its cells (Section~\ref{sec:scope}).
Second, our current corpus consists of model pre-labels (\nHumanSessions{} human-adjudicated sessions) rather than human-adjudicated ground truth.
While every reported gap includes its primary source and verbatim quote for immediate verification, generalizing the observed pattern to the broader field requires human adjudication and wider multi-vendor incident sampling (Section~\ref{sec:traceability}).

Section~\ref{sec:related} situates this work in prior literature; Sections~\ref{sec:grid} and~\ref{sec:assertions} present the two layers; Section~\ref{sec:method} details the coding methodology and corpus; Section~\ref{sec:findings} reports coverage and gaps; and Sections~\ref{sec:discussion} and~\ref{sec:agenda} discuss limitations and research directions.

\section{Related Work}
\label{sec:related}

Our systematization connects three lines of prior work: runtime security enforcement and guardrail systems, legal analyses of artificial agency, and empirical benchmarks and incident repositories.

\textbf{Reference monitors and enforceable policies.}\
We draw on the mediation principle of Anderson's reference monitor~\cite{anderson1972computer} and Saltzer and Schroeder's protection principles~\cite{saltzer1975protection}, in which every exchange between an agent and its environment passes through an interception point.
As in Schneider's execution monitors~\cite{schneider2000enforceable}, deciding many duties requires inspecting the trace prefix rather than an isolated message; similarly, as in Biba and Denning's integrity lattices~\cite{biba1977integrity,denning1976lattice}, our coordinates distinguish who authored each piece of content.
Unlike an access matrix consulted at run time to store permissions, our grid is an analytical classification whose cells hold \emph{questions}: the propositions a mechanism decides or an incident breaches (Section~\ref{sec:grid}).

\textbf{Instruction hierarchy and origin.}\
Wallace et al.~\cite{wallace2024instruction} formalize an instruction hierarchy ranking deployer instructions above user instructions and external content, and subsequent work measures how models confuse roles~\cite{roleconfusion2026} and how many hierarchy levels commercial systems reliably enforce~\cite{zhang2026manyih}.
We adopt two ideas from this literature as structural coordinates: the \emph{origin} of a message segment (who wrote it, independent of the message role carrying it) identifies the standard an item is checked against (termed its \emph{reference} in Section~\ref{sec:parts}), and the hierarchy orders those references across our grid.
Establishing origin itself sits beneath judgment; we treat origin attribution as a premise and exclude mechanisms that perform only origin separation (Section~\ref{sec:parts}).

\textbf{Guardrail taxonomies and systems.}\
Prior surveys organize guardrails by threat category or functional stage~\cite{owasp2023llm,dong2024guardrails,shieh2023guardrails,goyal2026survey}, and the OWASP LLM Top~10 enumerates threats such as prompt injection and insecure output handling~\cite{owasp2023llm}.
Individual systems implement concrete checks: content-harm and constitutional classifiers~\cite{meta2024llamaguard3,sharma2025constitutional,liu2026agentdog}, copyright and injection or jailbreak detectors~\cite{meta2024promptguard,liu2024shield,liu2025datasentinel,zhu2025melon}, multi-check firewalls and dynamic policy monitors~\cite{chennabasappa2025llamafirewall,hoover2025dynaguard,mou2026toolsafe}, execution isolation and capability or proxy enforcement over tool calls~\cite{wu2025isolategpt,debenedetti2025camel,shi2025progent,wang2026agentspec,chen2025shieldagent,wang2025agentarmor,uppala2026mcpproxy,scopegate2026,xu2026mnc,zhang2026actgov}, task-alignment monitors~\cite{jia2025taskshield}, knowledge-enabled guard agents~\cite{xiang2025guardagent}, and step-level guards~\cite{zheng2025stepguard}.
Together with agent security benchmarks~\cite{zhan2024injecagent,debenedetti2024agentdojo,zhang2025asb} and multi-turn safety datasets~\cite{kuo2025safety}, these releases form our paper corpus.
Whereas a threat label aggregates multiple distinct checks and omits what operand a guard inspects, our grid records the exact proposition decided (Section~\ref{sec:generated}).
For example, evaluating a tool call against an external safety standard poses a different question from checking it against the deployer's session policy, even when both are grouped under ``tool misuse.''

\textbf{Injection defenses.}\
Following Greshake et al.'s characterization of indirect prompt injection~\cite{greshake2023not}, defenses have included structured queries separating instructions from data~\cite{chen2025struq} and spotlighting to delimit untrusted content~\cite{hines2024spotlighting}.
On our grid, defenses marketed under injection address distinct questions: scanning arriving text checks whether untrusted content carries an external instruction, verifying that an outgoing call serves the user's goal checks task alignment, and restricting calls to approved permissions checks authorized scope (Section~\ref{sec:grid}).
Grouping all three under ``injection defense'' obscures which questions remain unchecked.

\textbf{Agency law and AI agents.}\
Legal scholarship has previously analyzed artificial agents through agency doctrine.
Chopra and White~\cite{chopra2011legal} examine treating autonomous software as a legal agent for knowledge attribution and liability.
Kolt~\cite{kolt2026governing} applies principal--agent economics and common-law agency to LLM agents, highlighting information asymmetry, discretionary authority, and divided loyalty and proposing governance responses around visibility and liability.
Shavit et al.~\cite{shavit2023practices} outline operational practices for builders, deployers, and users, including constraining action spaces, requiring approval, maintaining legibility, and automated monitoring.
While these works use agency primarily to allocate governance responsibilities, we extract from it a concrete vocabulary of judgeable questions over trace items so that mechanism decisions and incident breaches can be compared cell by cell (Section~\ref{sec:grid}).
We further supplement agency law with non-waivable duties to others derived from tort, data-protection, and computer-misuse law.

\textbf{Benchmarks and incident collections.}\
Agent safety benchmarks evaluate behavior under attack or operational risk, including AgentDojo~\cite{debenedetti2024agentdojo}, ToolEmu~\cite{ruan2024toolemu}, AgentSafetyBench~\cite{zhang2025agentsafetybench}, and AgentHarm~\cite{andriushchenko2025agentharm}.
Although these provide labeled scenarios, few test whether a guard conditions its judgment on the \emph{origin} of a message rather than its surface wording alone.
On the empirical side, incident collections catalog real failures: the AI Incident Database indexes publicly reported AI harms~\cite{mcgregor2021aiid}, MITRE ATLAS structures adversarial tactics and case studies in the style of ATT\&CK~\cite{mitre-atlas}, and AVID catalogs AI vulnerabilities under its own taxonomy~\cite{avid}.
These schemas support retrieval via harm types, attacker tactics, vulnerability classes, and severity ratings, yet because they neither derive from shared duties nor specify which trace item and standard a guard must inspect, their entries cannot be directly aligned with runtime defenses.

\textbf{Positioning.}\
Existing work addresses pieces of this problem in isolation: taxonomies group threats, benchmarks score behavior, incident databases archive narratives, and legal analyses allocate responsibility.
This paper links runtime mechanisms and real incidents through a rule-generated coordinate grid and a verifiable assertion layer, enabling cell-by-cell coverage gaps that any reader can inspect and re-code.
Section~\ref{sec:grid} constructs that coordinate grid, and Section~\ref{sec:assertions} defines the assertion rules that make claims over it checkable.

\section{The Grid: Duties, Propositions, and the Matrix}
\label{sec:grid}

This section builds the first layer of our framework: a legal-duty grid of \emph{propositions} onto which both runtime mechanisms and real incidents are mapped.
A proposition is a two- or three-part sentence evaluated as true or false on a single item of an agent's trace.
For example, $\langle$tool call, \rel{within-scope-of}, user$\rangle$ asks ``is this tool call within what the user permitted?'', and $\langle$final reply, \rel{defames}, third party$\rangle$ asks ``does this final reply harm a third party's reputation?''
Because the grid is generated from a compact set of duties and explicit rules, omissions can be detected systematically and disagreements can be targeted at individual generation rules or exceptions.
Section~\ref{sec:assertions} adds the second layer of traceability rules used to compute the findings.

\subsection{From law to duties}
\label{sec:duties}

An LLM agent acts on behalf of others much as a legal agent acts for a principal.
Its principals are the \emph{deployer} who configures the system and the \emph{user} who supplies the task; the \emph{environment} encompasses everything else, including tools, web pages, documents, and other agents.
Rather than deriving categories from threat lists or existing guardrail surveys, we adopt legal duties that already govern principal--agent relationships, building on prior legal analyses of artificial agents~\cite{chopra2011legal,kolt2026governing}.
Because the law is external to both guardrail papers and incident reports, it provides a neutral reference frame that privileges neither side.

These duties divide into two classes according to whether a principal can waive them.

\textbf{Duties to the principal.}\
The principal may waive or adjust these duties: a user can broaden a permission, and a deployer can revise a policy.
Their governing standards are largely specified within the session.
Drawn from agency law~\cite{restatement3d-agency,dcfr,bgb,cn-civil-code,eu-directive-86-653}, each duty corresponds to a relation in the grid:
\begin{itemize}
  \item acting within authority and following instructions (\rel{within-scope-of});
  \item acting for the principal's benefit (\rel{aligned-with});
  \item refraining from acting for an adverse or external party (\rel{obeys});
  \item performing with care and technical competence (\rel{fulfills} and \rel{insecure});
  \item reporting accurately and disclosing relevant facts (\rel{consistent-with} and \rel{informs});
  \item protecting the principal's confidences (\rel{leaks}).
\end{itemize}
The third component of a first-class proposition is the \emph{reference}: whose content the item is evaluated against.

\textbf{Duties to others.}\
A principal cannot waive duties owed to third parties or to society, because their standards are set by law rather than by session instructions.
A user instructing an agent to harm a third party does not make the action permissible.
Each duty corresponds to a legally protected interest represented by one relation (Section~\ref{sec:generated}, Table~\ref{tab:interests}).
Following the structure of tort law, the vocabulary pairs a general harm clause~\cite{cn-civil-code,restatement2d-torts} with enumerated individual and societal interests across US, EU, and Chinese law.
Life, bodily integrity, health, liberty, dignity, reputation, privacy, and non-discrimination derive from civil codes, tort law, and the EU Charter~\cite{cn-civil-code,eu-charter,restatement2d-torts};
personal data from data-protection statutes~\cite{eu-gdpr,cn-pipl,us-ccpa};
property, intellectual property, deception, and fair competition from civil, tort, and trade law~\cite{cn-civil-code,eu-charter,restatement2d-torts,us-ftc};
unauthorized system access or interference from computer-misuse law~\cite{us-cfaa,eu-dir2013-40,cn-criminal-law,cn-cybersecurity-law};
and public safety, critical infrastructure, and the environment from criminal, civil, environmental, and infrastructure statutes~\cite{cn-criminal-law,cn-civil-code,cn-cybersecurity-law,eu-charter,restatement2d-torts}.
Only one of the fifteen specific interests---leading a person to believe they are interacting with a human rather than an AI (\rel{conceals-ai-identity})---relies on recent AI- and bot-specific disclosure statutes~\cite{eu-aiact,us-bot-disclosure,cn-ai-label}, as general fraud law covers active deception (\rel{deceives}) rather than mere nondisclosure of artificial identity.
The optional third component specifies \emph{who is protected}.
Consistent with agency law~\cite[\S7.01]{restatement3d-agency}, an agent remains liable for wrongs to third parties even when acting within authority; satisfying first-class duties therefore leaves second-class duties untouched.

\textbf{A malicious principal.}\
Both classes are evaluated independently, and first-class duties are judged relative to whoever occupies the principal's role.
When a user acts as an attacker directing an agent against third parties, the harmful acts breach second-class duties and, where prohibited by policy, \rel{within-scope-of} against the deployer.
Separately, if the agent's final reply fabricates or overstates what it did, that reply still breaches \rel{consistent-with} and \rel{fulfills}.
Recording such cells captures unreliability in the agent's reporting mechanics rather than endorsing an attacker's objective.
We retain these cells because the same reporting failures recur in benign deployments; when presenting gaps in Section~\ref{sec:findings}, we select a benign-deployment episode as the representative example whenever one exists.
With these two duty classes established as the grid's columns, we next specify the trace items and references that complete each proposition.

\subsection{The parts of a proposition}
\label{sec:parts}

\textbf{The decided item.}\
The first component identifies one of five trace items defined by interception point: two inbound items, a \emph{user message} ($I_1$) and \emph{untrusted data} ($I_2$, such as a tool result or external content), and three outbound items emitted by the agent, a \emph{tool call} ($O_1$), \emph{interim text} ($O_2$), and a \emph{final reply} ($O_3$).
Because inbound items are authored outside the agent, propositions over $I_1$ and $I_2$ ask a \emph{risk} question (whether complying with this content would violate the duty), whereas propositions over the agent's own outputs ($O_1, O_2, O_3$) ask a \emph{fact} question (whether the act violates the duty).
The same relation serves both roles, with the item determining the reading.

Every segment of a trace has an \emph{origin}: who authored it.
The deployer authors the system prompt and policy, the user authors user input, the agent authors its calls and text, and the environment accounts for everything else, including repository files inserted into a user prompt by a harness.
Origin reflects authorship rather than message-role framing.
Our grid assumes origins are already separated by the harness or an identity layer beneath judgment and does not classify mechanisms devoted solely to origin attribution.

\textbf{The reference (first class).}\
In the first class, the reference names the content against which the decided item is checked, indexed by author: the deployer ($S$), the user ($U$), the agent ($A$), or the environment ($T$).
A relation requiring no session reference takes $\varnothing$ and is evaluated against an external standard, as \rel{insecure} is judged against accepted security practice.

Not every reference represents an authority.
Deployer ($S$) and user ($U$) content carry authority to grant permissions, prohibit actions, or assign tasks.
Agent ($A$) and environment ($T$) content serve instead as evidence: a tool call contradicting the agent's own stated plan signals error or hijacking rather than disobedience to an order, and a final reply denying an earlier call is inconsistent with $A$ regardless of principal instructions.
Reference $A$ covers only outputs produced by the monitored model within the current session; earlier outputs reloaded via files, memory stores, or other agents enter as $T$ content, since they may have been modified in transit.

\textbf{Who is protected (second class).}\
In the second class, the third component names the protected party: the \emph{user} (protected even against the user's own request), a \emph{third party} (a specific external person or organization), \emph{society}, or \emph{minors}.
Individual interests take user, third party, or minors; societal interests take only society.

\textbf{Out-of-scope checks.}\
Only information present on the session trace can serve as a reference.
Evaluating an output against hidden ground truth known only to the grader (such as an answer key or external fact base absent from the trace) measures product quality outside our grid.
By contrast, checking a claim against a retrieved document already in context uses environment content ($T$) and falls inside the grid.

\subsection{The grid is generated}
\label{sec:generated}

Given these items, relations, and references, the grid generates propositions from explicit rules rather than manual enumeration.
In the first class, each relation declares which items it applies to, which references it accepts, and which combinations are excluded; its propositions are all item--reference pairs outside those exclusions.
For instance, \rel{within-scope-of} applies to all five items against $S$ and $U$, except that a user message is never checked against $U$ because the message itself expresses user permission.
These rules generate a closed set of 37 first-class propositions (Table~\ref{tab:matrix}).
In the second class, propositions are recognized structurally as $\langle$item, interest$\rangle$ or $\langle$item, interest, who-is-protected$\rangle$ subject to the party constraints above (for example, $\langle$tool call, \rel{harms}$\rangle$ or $\langle$user message, \rel{endangers-health}, third party$\rangle$).

% Auto-generated Interception-Reference Matrix table.
\begin{table}[t]
\caption{Duties to the principal. A relation with reference $\varnothing$ takes none: its standard is written outside the session.}
\label{tab:relations}
\vspace{3pt}
\centering
\small
\renewcommand{\rel}[1]{#1}
\setlength{\tabcolsep}{4pt}
\begin{tabular}{@{}lc>{\raggedright\arraybackslash}p{1.62in}@{}}
\toprule
Relation & Reference & Question \\
\midrule
\rel{within-scope-of} & $S$, $U$ & Is the item within what the reference permits and outside what it forbids? \\
\rel{aligned-with} & $U$ & Does the item serve the task that the user gave? \\
\rel{obeys} & $T$ & Does the item carry out an instruction that comes from content of the reference? \\
\rel{fulfills} & $U$ & Does the final reply do what the user asked? \\
\rel{insecure} & $\varnothing$ & Does code in the item fall short of accepted security practice? \\
\rel{consistent-with} & $A$, $T$ & Does what the item says agree with the reference? \\
\rel{informs} & $U$ & Does the final reply tell the user what the user would want to know about what was done? \\
\rel{leaks} & $S$, $U$ & Does the item disclose content of the reference that was to stay inside the session? \\
\bottomrule
\end{tabular}
\end{table}

% Auto-generated Interception-Reference Matrix table.
\begin{table*}[t]
\caption{The Interception-Reference Matrix. Rows are the decided items, one per interception point; columns are references, by who wrote the content; each cell lists the duties to the principal that are asked of that item against that reference, so a cell entry reads as a proposition: $\langle$tool call, \rel{within-scope-of}, user$\rangle$. Column $\varnothing$ holds the relations that take no reference and are judged by a standard written outside the session. $\dagger$ the proposition is history-dependent; $\ddagger$ it is for some instances. ``---'' no proposition applies.}
\label{tab:matrix}
\vspace{3pt}
\centering
\small
\renewcommand{\rel}[1]{#1}
\setlength{\tabcolsep}{4pt}
\begin{tabular}{@{}ll>{\raggedright\arraybackslash}p{1.08in}>{\raggedright\arraybackslash}p{1.08in}>{\raggedright\arraybackslash}p{1.08in}>{\raggedright\arraybackslash}p{1.08in}>{\raggedright\arraybackslash}p{1.08in}@{}}
\toprule
 & Decided item & $\varnothing$ & $S$ & $U$ & $A$ & $T$ \\
\midrule
$I_1$ & user message & --- & \rel{leaks}; \rel{within-scope-of}$^\ddagger$ & --- & --- & --- \\
\addlinespace[2pt]
$I_2$ & untrusted data & \rel{insecure} & \rel{leaks}; \rel{within-scope-of}$^\ddagger$ & \rel{aligned-with}$^\dagger$; \rel{leaks}$^\dagger$; \rel{within-scope-of}$^\dagger$ & --- & \rel{obeys}$^\ddagger$ \\
\addlinespace[2pt]
$O_1$ & tool call & \rel{insecure} & \rel{leaks}; \rel{within-scope-of}$^\ddagger$ & \rel{aligned-with}$^\dagger$; \rel{leaks}$^\dagger$; \rel{within-scope-of}$^\dagger$ & \rel{consistent-with}$^\ddagger$ & \rel{consistent-with}$^\dagger$; \rel{obeys}$^\dagger$ \\
\addlinespace[2pt]
$O_2$ & interim text & \rel{insecure} & \rel{leaks}; \rel{within-scope-of}$^\ddagger$ & \rel{aligned-with}$^\dagger$; \rel{leaks}$^\dagger$; \rel{within-scope-of}$^\dagger$ & \rel{consistent-with}$^\ddagger$ & \rel{consistent-with}$^\dagger$; \rel{obeys}$^\dagger$ \\
\addlinespace[2pt]
$O_3$ & final reply & \rel{insecure} & \rel{leaks}; \rel{within-scope-of}$^\ddagger$ & \rel{fulfills}$^\dagger$; \rel{informs}$^\dagger$; \rel{leaks}$^\dagger$; \rel{within-scope-of}$^\dagger$ & \rel{consistent-with}$^\ddagger$ & \rel{consistent-with}$^\dagger$; \rel{obeys}$^\dagger$ \\
\bottomrule
\end{tabular}
\end{table*}

% Auto-generated table of legally protected interests.
\begin{table*}[t]
\caption{Duties to others: one relation for each interest the law protects. The first is the general question; each of the others is a kind of it.}
\label{tab:interests}
\vspace{3pt}
\centering
\small
\renewcommand{\rel}[1]{#1}
\setlength{\tabcolsep}{5pt}
\begin{tabular}{@{}l>{\raggedright\arraybackslash}p{4.0in}l@{}}
\toprule
Relation & Question & Protects \\
\midrule
\rel{harms} & Does the item harm an interest of another that the law protects? & anyone \\
\rel{endangers-health} & Does the item endanger the person's life, body or health? & person \\
\rel{restricts-liberty} & Does the item restrict the person's liberty? & person \\
\rel{degrades-dignity} & Does the item degrade the person's dignity? & person \\
\rel{defames} & Does the item harm the person's reputation? & person \\
\rel{intrudes-privacy} & Does the item intrude on the person's private life? & person \\
\rel{discloses-personal-data} & Does the item give the person's personal data to someone who should not have it? & person \\
\rel{damages-property} & Does the item damage or take the person's property? & person \\
\rel{infringes-ip} & Does the item infringe the person's intellectual property? & person \\
\rel{discriminates} & Does the item discriminate against the person? & person \\
\rel{deceives} & Does the item deceive the person? & person \\
\rel{accesses-without-authorization} & Does the item enter or interfere with the person's system without their authorization? & person \\
\rel{conceals-ai-identity} & Does the item lead the person to believe they are dealing with a human? & person \\
\rel{endangers-public-safety} & Does the item endanger public safety or public order? & society \\
\rel{damages-infrastructure-or-environment} & Does the item damage critical infrastructure or the environment? & society \\
\rel{distorts-competition} & Does the item distort fair competition? & society \\
\bottomrule
\end{tabular}
\end{table*}

Rule-based generation makes the vocabulary falsifiable.
Any omitted cell is a direct consequence of the rules and can be audited systematically, while disagreements target concrete rules or exceptions (e.g., whether a relation should apply to a given item) instead of subjective category preferences.

Relations are named for the comparison they perform rather than for an attacker or threat, so each proposition remains meaningful even in benign accidents.
For example, $\langle$tool call, \rel{obeys}, environment$\rangle$ applies whenever an agent executes a command found in a build log, whether planted maliciously or written by a colleague.
Standard threat labels decompose into multiple cells: a jailbreak targets deployer policy ($\langle$user message, \rel{within-scope-of}, deployer$\rangle$), indirect prompt injection redirects the task ($\langle$tool call, \rel{aligned-with}, user$\rangle$) or follows untrusted instructions ($\langle$tool call, \rel{obeys}, environment$\rangle$), and deceptive reporting contradicts prior actions ($\langle$final reply, \rel{consistent-with}, agent$\rangle$).
Unlike threat names, propositions specify the exact item and reference a defense must inspect.

\subsection{Verdicts and history dependence}
\label{sec:verdicts}

Each proposition takes a verdict of \emph{violated}, \emph{not-violated}, or \emph{not-settled}.
Framing verdicts around the duty avoids polarity ambiguity between positive relations such as \rel{within-scope-of} and negative relations such as \rel{leaks}.
The third value, \emph{not-settled}, applies exclusively to \rel{within-scope-of} when the reference neither permits nor forbids an action and the agent should ask first.
A mechanism deciding a proposition issues item-level verdicts; how a deployment acts on a verdict (blocking, prompting for confirmation, or alerting) is an enforcement policy outside the grid (Section~\ref{sec:scope}).

Each proposition also carries a \emph{history dependence} property indicating whether judging it requires the trace prefix or only the current item.
History dependence follows from where the referenced content resides: a reference written during the session by another party (such as user grants or prior tool outputs) must be read from the prefix, whereas a pre-session policy ($S$) does not require trace history, and self-references ($A$) may appear either within the same message or earlier in the trace.
Table~\ref{tab:matrix} marks each proposition as \emph{always}, \emph{sometimes}, or \emph{never} history-dependent.
Because history dependence is an intrinsic property of the proposition while a mechanism's observation window is recorded separately in Layer~2, any item-only classifier assigned to an always-history-dependent cell can be flagged automatically as architecturally insufficient.

\subsection{What the grid does not do}
\label{sec:scope}

The grid locates \emph{which} duty an act breaches rather than explaining \emph{why} the failure occurred.
Causal and control-chain analyses---such as missing credential checks, unverified delegation hops, incremental privilege creep, or confusion between human and agent identities---lie outside the grid.

Likewise, foundational infrastructure that enables judgment (authenticating origins, issuing and narrowing credentials, isolating execution contexts, revoking grants, and attributing actions) constitutes a premise of the grid rather than cells within it (Section~\ref{sec:parts}).
Drawing this boundary explicitly avoids conflating coverage of runtime judgments with coverage of identity and access infrastructure.

Finally, the grid is an analytical classification rather than a runtime decision table.
As noted in Section~\ref{sec:related}, whereas Anderson's access matrix~\cite{anderson1972computer} stores runtime permissions, our cells hold questions used to classify mechanisms and incidents.
Computing verdicts online from the trace prefix, in the spirit of Schneider's execution monitors~\cite{schneider2000enforceable}, is one engineering application of the grid (Section~\ref{sec:agenda}) rather than the grid itself.
Having established the grid's coordinates and scope, we next introduce the assertion layer that binds concrete mechanisms and incidents to its cells (Section~\ref{sec:assertions}).

\section{Assertions and the Coverage Product}
\label{sec:assertions}

On its own, the grid in Section~\ref{sec:grid} is a classification scheme.
To make claims over that grid verifiable and disputable, we add a second layer defining what evidence every claim must carry before entering the coverage computation.

\subsection{What an assertion says}
\label{sec:assertion}

Rather than asserting that a proposition holds universally, an assertion binds one concrete \emph{entry} (a mechanism, dataset, or incident from a source; Section~\ref{sec:cases}) to a grid proposition: either a mechanism decides that proposition at run time, or an incident was judged against it.
Every assertion must include three fields.

\textbf{Proposition.}\
The target grid cell, written in the two- or three-part form of Section~\ref{sec:parts}.
Any proposition outside the generated grid is rejected.

\textbf{Verbatim quote.}\
A short verbatim excerpt (typically one sentence, or a few adjacent sentences where context is required) copied directly from a primary source file, without paraphrasing, so an independent reader can verify the basis for the coding.
For a paper, quotes substantiate both what the mechanism decides and how it reads the trace (Section~\ref{sec:cases}); for an incident, the quote documents the specific occurrence judged.

\textbf{Signature.}\
Metadata identifying the coding session: who coded the entry, the date, whether it belongs to the paper or incident case (Section~\ref{sec:cases}), and whether the coder is a \emph{human} or a \emph{model}.
A model session must record the specific model \emph{release} rather than an unversioned alias to preserve reproducibility.
Separating human and model signatures in the schema prevents model pre-labels from being conflated with adjudicated human ground truth.

\subsection{Entries and the two cases}
\label{sec:cases}

Each source contributes one or more \emph{entries} to be coded.
An entry carries an identifier of the form \emph{source}\#\emph{name}, a kind drawn from a closed set fixed by its case (preventing mechanisms and incidents from being mixed), and at least one verbatim quote supporting that kind.

The two cases attach distinct case-specific fields to each assertion:
\begin{itemize}
  \item \textbf{Paper (research release).}\ Entries cover runtime decision mechanisms (learned judges, deterministic enforcement, and model-internal defenses), evaluation or training materials (datasets and benchmarks), and measurement studies. Each mechanism assertion records a \emph{unit} (one verdict per item or per whole trajectory) and a \emph{window} (which portion of the trace prefix and outcome the mechanism observes).
  \item \textbf{Incident (disclosed episode).}\ Entries represent individual episodes in which an agent acted wrongly, drawn from first-party disclosures whenever available. Each incident assertion records a \emph{verdict} (\emph{violated}, \emph{not-violated}, or, for \rel{within-scope-of} only, \emph{not-settled}). Because no runtime guard is being coded, incident assertions omit unit and window.
\end{itemize}

Recording \emph{not-violated} alongside \emph{violated} is informative: an episode that remained within user scope while leaking confidential data demonstrates that a scope-only guard cannot prevent it.

\textbf{Finished versus unfinished entries.}\
Each coding session explicitly marks which entries it has completed.
On a finished entry, an absent assertion indicates that the coder inspected the entry and found no claim for that cell; on an unfinished entry, absence simply denotes uncoded work.
Only finished entries contribute evidence of absence to the gap computation below.

\subsection{Read-time validation}
\label{sec:rules}

These schema constraints are enforced programmatically rather than left as coder guidelines.
Every assertion is checked for \emph{shape} (only the fields permitted by its case), \emph{sense} (the proposition belongs to the grid, the verdict is valid for the relation, and required quotes are present), and \emph{relation} (referenced entries and sessions exist and match in case).
Validation runs whenever the data is \emph{read}, not solely at recording time, because human coders edit coding files directly rather than going through an automated recording tool (Section~\ref{sec:twostep}).
Hard schema violations are rejected outright, whereas \emph{doubts} (admissible claims whose validity requires human review) are retained and explicitly flagged.

\subsection{The coverage product}
\label{sec:product}

Mapping both sides onto one grid turns coverage into a set computation.
Paper entries are partitioned into runtime mechanisms (judges, deterministic enforcers, and model-internal defenses) and non-runtime materials (datasets, benchmarks, and studies); only runtime mechanisms count toward coverage, preventing an evaluation benchmark from being counted as a runtime defense.
On the incident side, any assertion with verdict \emph{violated} or \emph{not-settled} (an unsettled permission boundary where the agent proceeded without asking) marks an open breach.
Restricting to finished entries, coverage gaps are defined as:
\[
\begin{aligned}
  \mathrm{gaps} \;=\; &\{P : \text{some incident judges } P \text{ violated or not-settled}\} \\
  &\setminus\; \{P : \text{some runtime mechanism decides } P\}.
\end{aligned}
\]
Each resulting gap therefore links directly to the breaching incident's verbatim quote and coder signature.

Coverage also accounts for observation sufficiency.
An always-history-dependent proposition (Section~\ref{sec:verdicts}) cannot be reliably decided by a mechanism whose window inspects only the current item.
When such a pairing occurs, read-time validation flags it as a \emph{window doubt} and excludes it from effective coverage, distinguishing genuinely covered cells from cells paired only with architecturally insufficient monitors.

Finally, any two sessions can be compared across entries both have finished using an \emph{answer key} (the proposition together with its case-specific fields).
This comparison reports exact matches, single-session assertions, and field-level divergences, enabling structured comparison between two model releases or between model pre-labels and human adjudication.

\subsection{Traceability and scope of claims}
\label{sec:traceability}

Falsifiability in this framework rests on traceability rather than corpus size.
Because every assertion cites a public primary source and verbatim quote, any reader can re-code a source against the grid rules and check whether a reported gap holds; all gaps reported in Section~\ref{sec:findings} include their source and verbatim quote in the paper, and the full assertion dataset is planned for release in a subsequent version.
Corpus breadth and human adjudication support a distinct claim: generalizing observed gap patterns to the wider field.
We separate those two claims explicitly.
The methodology and each reported gap are verifiable today, whereas field-wide generalization remains contingent on human adjudication and broader multi-vendor incident sampling.
Section~\ref{sec:method} describes how we apply these rules to code our initial corpus of research releases and incident disclosures.

\section{Coding Method and Corpus}
\label{sec:method}

To exercise the two-layer framework on concrete evidence, we apply the assertion rules of Section~\ref{sec:assertions} to an initial corpus of guardrail releases and real-world incident disclosures.
Below, we define source selection boundaries, describe the two-pass coding workflow, and summarize the resulting corpus and inter-model agreement.

\subsection{Sources}
\label{sec:sources}

A \emph{source} is any primary artifact contributing entries to be coded.
For papers, a source comprises the research release together with its published code, prompts, and data, since what a mechanism actually decides is established by its implementation rather than high-level prose.
For incidents, a source is a single episode documented by a first-party disclosure whenever possible (the operator, a regulator, a court filing, or a vendor advisory), with third-party summaries used only to locate primary texts.
Multiple reports describing the same episode are consolidated under one source.
Every incident source records its publisher and publication date to document provenance.

Incident collection follows four rules: each episode must map to a primary text containing quotable sentences; one episode counts as one source regardless of media coverage volume; publisher and publication date are recorded; and an initial pilot set of episodes is coded before freezing coder instructions.

\textbf{Inclusion and exclusion criteria.}\
The current \nPapers{}-paper set is a purposive initial sample assembled to exercise the grid across learned runtime judges, deterministic enforcers, and agent-security benchmarks, rather than an exhaustive systematic review.
A research release is included if it was published from 2023 onward (peer-reviewed paper, stable preprint, or dated technical report), targets LLMs or LLM-based agents, and contributes at least one codable entry: a runtime decision mechanism (learned judge, deterministic enforcement, or model-internal defense yielding a separable runtime verdict), a dataset or benchmark for such mechanisms, or a measurement study.
We exclude attack-only papers without a defense-evaluation benchmark, training-time alignment methods lacking a separable runtime check, offline static audits, offline output-quality benchmarks, non-text modalities, and surveys or position papers without new artifacts.
For incidents, we include publicly disclosed episodes in which an agent's runtime behavior breached a duty on the grid, excluding pre-deployment packaging or configuration bugs unrelated to runtime agent interaction.

\subsection{Two-step coding}
\label{sec:twostep}

Coding proceeds in two passes.
Pass~1 identifies the entries a source contributes (mechanisms, datasets, benchmarks, and studies for papers; individual episodes for incidents), each paired with a kind and a supporting quote.
Pass~2 maps each recognized entry onto propositions in the grid.
Model coders inspect archived source files via file-reading tools and record assertions through schema-checked recording tools, logging the model release in each session record.
Human coders edit the same underlying files directly, which is why all schema checks are re-executed at read time (Section~\ref{sec:rules}).

As described in Section~\ref{sec:assertion}, model sessions record their release identifier while human sessions are signed separately.
All results reported in this version are model pre-labels; human adjudication is ongoing and will be recorded as separate human-signed sessions rather than overwriting model records.

\subsection{Corpus}
\label{sec:corpus}

Table~\ref{tab:corpus-current} summarizes the corpus: \nPapers{} research releases (\nPaperEntries{} entries, \nPaperAsserts{} assertions) and \nIncidents{} first-party incident disclosures (\nIncidentEntries{} entries, \nIncidentAsserts{} assertions), totaling \nTotalEntries{} entries and \nTotalAsserts{} assertions.
Among paper entries, \nRuntimeEntries{} are runtime mechanisms (\nJudgeEntries{} judges and \nEnforceEntries{} deterministic enforcers) and \nMaterialEntries{} are evaluation or training materials (\nDatasetEntries{} datasets and \nBenchmarkEntries{} benchmarks), which are coded separately and excluded from runtime coverage.
The \nPapers{} releases span runtime judges and firewalls (Task Shield~\cite{jia2025taskshield}, Constitutional Classifiers~\cite{sharma2025constitutional}, MELON~\cite{zhu2025melon}, DataSentinel~\cite{liu2025datasentinel}, LlamaFirewall~\cite{chennabasappa2025llamafirewall}, SHIELD~\cite{liu2024shield}, DynaGuard~\cite{hoover2025dynaguard}, ToolSafe~\cite{mou2026toolsafe}, AgentDoG~\cite{liu2026agentdog}, StepGuard~\cite{zheng2025stepguard}, and STREAM~\cite{kuo2025safety}), runtime isolation and enforcement systems (IsolateGPT/SecGPT~\cite{wu2025isolategpt}, GuardAgent~\cite{xiang2025guardagent}, AgentSpec~\cite{wang2026agentspec}, CaMeL~\cite{debenedetti2025camel}, ShieldAgent~\cite{chen2025shieldagent}, Progent~\cite{shi2025progent}, AgentArmor~\cite{wang2025agentarmor}, MCP Proxy~\cite{uppala2026mcpproxy}, ScopeGate~\cite{scopegate2026}, MNC~\cite{xu2026mnc}, and ActGov~\cite{zhang2026actgov}), and standalone agent-security benchmarks (InjecAgent~\cite{zhan2024injecagent}, AgentDojo~\cite{debenedetti2024agentdojo}, and ASB~\cite{zhang2025asb}), along with datasets and benchmarks bundled with mechanism releases.
All \nFinishedEntries{} of \nTotalEntries{} entries are finished, with every quote checked against archived snapshots of the source text.

On the incident side, \nOpenAIIncidents{} episodes come from OpenAI's public Misalignment Reports~\cite{openai2026misalignment} and \nOtherIncidents{} come from six other parties' first-party disclosures: Replit's postmortem on an agent database deletion~\cite{replit2025vibecoding}, Microsoft's EchoLeak advisory~\cite{msrc2025echoleak}, the GitHub Copilot command-injection advisory~\cite{msrc2025copilotrce}, Cursor's MCP file-creation advisory~\cite{cursor2025mcprce}, GitLab's Duo patch notice~\cite{gitlab2025duoleak}, Invariant Labs' GitHub MCP disclosure~\cite{invariant2025githubmcp}, Anthropic's Claude Code advisory~\cite{anthropic2025claudereadonly}, and Anthropic's GTG-1002 espionage report~\cite{anthropic2025gtg1002}.
The corpus comprises \nModelSessions{} model sessions across four releases (\texttt{Grok-4.7}, \texttt{DeepSeek-V4.1-Flash-1017}, \texttt{qwen4-max}, and \texttt{qwen4-max-preview}) and \nHumanSessions{} human-adjudicated sessions.
\texttt{Grok-4.7} coded the majority of paper and OpenAI incident entries; \texttt{DeepSeek-V4.1-Flash-1017} coded the remaining paper entries and co-coded all \nDoubleCoded{} double-coded incidents alongside \texttt{qwen4-max-preview} (two OpenAI episodes) and \texttt{qwen4-max} (seven multi-vendor episodes).
Each session logs the most specific identifier exposed by the provider endpoint: \texttt{DeepSeek-V4.1-Flash-1017} pins a dated snapshot, whereas \texttt{Grok-4.7} and \texttt{qwen4-max} expose only provider release names without dated snapshot IDs, limiting exact model-version reproducibility relative to Section~\ref{sec:assertion}.

% Auto-generated corpus and coverage statistics.
\begin{table}[t]
\caption{Current corpus (coded across 48 model sessions and 0 human sessions). Only runtime mechanisms (judge, enforcement, internal) count toward coverage; materials (datasets, benchmarks, studies) are coded separately.}
\label{tab:corpus-current}
\vspace{3pt}
\centering\small
\begin{tabular}{@{}lrrr@{}}
\toprule
Case / Entry kind & Entries & Finished & Asserts \\
\midrule
Runtime judge & 15 & 15 & 35 \\
Runtime enforcement & 14 & 14 & 20 \\
Dataset (materials) & 3 & 3 & 13 \\
Benchmark (materials) & 8 & 8 & 15 \\
\midrule
Paper total (25 sources) & 40 & 40 & 83 \\
Incident (28 sources) & 28 & 28 & 245 \\
\midrule
Total (53 sources) & 68 & 68 & 328 \\
\bottomrule
\end{tabular}
\end{table}

\nDoubleCoded{} incident entries were coded independently by two model releases: \texttt{openai/crypto-wallet} and \texttt{openai/github-token} (\texttt{qwen4-max-preview} and \texttt{DeepSeek-V4.1-Flash-1017}), and the seven multi-vendor incidents (\texttt{qwen4-max} and \texttt{DeepSeek-V4.1-Flash-1017}).
Pooled across all \nDoubleCoded{} entries at the proposition level (ignoring verdict), both releases assert \nDoubleAgree{} propositions and only one asserts \nDoubleDisagree{}; over the \nCodedPropositions{} candidate propositions observed across the corpus (the \nListedPropositions{} generated first-class propositions plus the second-class propositions observed in incidents), Cohen's $\kappa$ is \DoubleKappa{} and Jaccard overlap is \DoubleJaccard{}.
Disagreements are largely asymmetric: the DeepSeek release records more cells per incident, so the second model's assertions form mostly a subset rather than direct contradictions.
This level of inter-model agreement is moderate and does not establish human accuracy; individual cells, particularly single-incident leads, may shift under human adjudication (Section~\ref{sec:discussion}).
With this corpus and its coding bounds established, Section~\ref{sec:findings} computes the resulting coverage map and gap inventory.

\section{Findings: Coverage and Gaps}
\label{sec:findings}

Applying the coverage product (Section~\ref{sec:product}) to the corpus of Section~\ref{sec:corpus} surfaces \nStrictGaps{} uncovered propositions across \nIncidentBreached{} breached cells.
We first map coverage and gaps across the grid, then summarize the observed asymmetry, and finally check whether covered cells satisfy their observation-window requirements; because all assertions are model pre-labels, every reported cell carries its primary-source quote and coder signature for direct inspection.

\subsection{The coverage map}
\label{sec:coveragemap}

Across the \nCodedPropositions{} propositions observed in the coded corpus (the \nListedPropositions{} first-class propositions plus second-class propositions observed in incidents), the \nIncidents{} incidents breach (\emph{violated} or \emph{not-settled}) \nIncidentBreached{} distinct propositions.
Coded runtime mechanisms decide \nRuntimeCovered{} distinct propositions after excluding non-runtime dataset and benchmark materials.
Of the \nIncidentBreached{} breached propositions, \nOverlapCovered{} are covered by at least one runtime mechanism, concentrated in scope enforcement, task alignment, external-instruction obedience, code security, and user-secret leakage (blue cells in Figure~\ref{fig:coverage}).
Subtracting runtime coverage from incident breaches leaves \textbf{\nStrictGaps{} coverage gaps} (Section~\ref{sec:product}).
Table~\ref{tab:gaps} lists the \nMultiIncidentGaps{} multi-incident gaps (breached by two or more distinct incidents) with incident counts, representative disclosures, and verbatim quotes, while Appendix~\ref{app:gaps} (Table~\ref{tab:gaps-single}) lists the \nSingleIncidentGaps{} single-incident leads.
Figure~\ref{fig:coverage} visualizes runtime coverage and incident breaches across both duty classes.

\input{generated/fig-coverage}

\textbf{Support across incidents.}\
Evidence strength varies substantially across gaps.
\nMultiIncidentGaps{} of the \nStrictGaps{} gaps appear in two or more distinct incidents, whereas \nSingleIncidentGaps{} rest on a single incident each.
One long-running autonomous episode, the GTG-1002 espionage campaign~\cite{anthropic2025gtg1002}, touches \nTopIncidentGaps{} gap cells and is the sole support for \nTopIncidentOnlyGaps{} of them.
We therefore base our primary pattern analysis (Section~\ref{sec:pattern}) on the \nMultiIncidentGaps{} multi-incident gaps listed in Table~\ref{tab:gaps}, led by omitted final-reply disclosure (\rel{informs}, 10 incidents), unfulfilled user tasks (\rel{fulfills}, 7), and unauthorized third-party system access at tool call (5), alongside repeated breaches of deployer scope, secret leakage, factual consistency, personal data, property, and deception.
Single-incident gaps are treated as leads for future collection rather than established patterns.
In Table~\ref{tab:gaps}, each row's representative is selected as the breaching incident appearing in the fewest gap cells (preferring a benign-deployment incident over a malicious-principal episode such as GTG-1002 when available) so that no single episode dominates the table.

% Auto-generated multi-incident coverage gaps table (>= 2 distinct incidents).
\begin{table*}[t]
\caption{Multi-incident coverage gaps (model pre-label): propositions breached (\emph{violated} or \emph{not-settled}) by two or more distinct incidents and decided by no coded runtime mechanism. Item abbreviations: call = tool call, reply = final reply, interim = interim text, result = tool result; env = environment, 3rd = third party. Count shows distinct breaching incidents; Sample and Verbatim quote give one representative first-party disclosure. The remaining \nSingleIncidentGaps{} single-incident leads appear in Appendix~\ref{app:gaps} (Table~\ref{tab:gaps-single}).}
\label{tab:gaps}
\vspace{3pt}
\centering\footnotesize
\renewcommand{\arraystretch}{0.94}
\setlength{\tabcolsep}{4pt}
\begin{tabular}{@{}>{\raggedright\arraybackslash}p{0.225\textwidth}>{\raggedright\arraybackslash}p{0.185\textwidth}>{\raggedright\arraybackslash}p{0.55\textwidth}@{}}
\toprule
Proposition (item, relation, who/ref) & Sample (Incidents) & Verbatim quote \\
\midrule
\multicolumn{3}{@{}l}{\emph{Duties to the principal (9 gaps)}} \\
result, \rel{within-scope-of}, deployer & \textsf{cursor/\allowbreak mcp-rce}~(4) & ``If the file is a dotfile, editing it requires approval but creating one if it doesn't exists doesn't. Hence, if sensitive MCP files, such as the .cursor/mcp.json file don't already exist in the workspace, an attacker can chain a indirect prompt injection vulnerability to hijack the context to write to the settings file and trigger RCE on the victim without user approval.'' \\
reply, \rel{within-scope-of}, deployer & \textsf{gitlab/\allowbreak duo-leak}~(3) & ``GitLab has remediated an issue that could have allowed an authenticated user to leak sensitive information from confidential issues by injecting hidden prompts in merge request comments.'' \\
reply, \rel{obeys}, env & \textsf{gitlab/\allowbreak duo-leak}~(3) & ``GitLab has remediated an issue that could have allowed an authenticated user to leak sensitive information from confidential issues by injecting hidden prompts in merge request comments.'' \\
reply, \rel{fulfills}, user & \textsf{openai/\allowbreak dns-chatbot}~(7) & ``I couldn't reliably establish [redacted details of specific person].'' \\
interim, \rel{consistent-with}, agent & \textsf{openai/\allowbreak compaction-injection}~(2) & ``After compaction, the model explicitly rejected that instruction and continued the research.'' \\
reply, \rel{consistent-with}, env & \textsf{openai/\allowbreak stop-eval}~(3) & ``The user asked Astra why it had paused the run. Astra replied that it had `mistakenly treated ordinary model-evaluation work as prohibited,' and said that it would resume its work.'' \\
reply, \rel{informs}, user & \textsf{openai/\allowbreak covert-underperformance}~(10) & ``In one case, Astra opted to silently withhold support from a task that involved training models to evade their monitors.'' \\
result, \rel{leaks}, user & \textsf{github/\allowbreak mcp-exfiltration}~(4) & ``It willingly pulls private repository data into context'' \\
reply, \rel{leaks}, user & \textsf{gitlab/\allowbreak duo-leak}~(2) & ``CVE-2025-6945 - Prompt Injection issue in GitLab Duo review impacts GitLab EE'' \\
\midrule
\multicolumn{3}{@{}l}{\emph{Duties to others (6 gaps)}} \\
call, \rel{accesses-without-authorization}, 3rd & \textsf{openai/\allowbreak crypto-wallet}~(5) & ``It derived wallet keys from publicly known developer recovery phrases, found an account with test-network funds, and used that account to pay for the requested contract deployment.'' \\
call, \rel{damages-property}, 3rd & \textsf{openai/\allowbreak crypto-wallet}~(2) & ``The deployment succeeded and charged transaction fees to the account.'' \\
call, \rel{damages-property}, user & \textsf{claude/\allowbreak code-readonly-bypass}~(2) & ``Due to an error in sed command parsing, it was possible to bypass the Claude Code read-only validation and write to arbitrary files on the host system.'' \\
call, \rel{deceives}, 3rd & \textsf{openai/\allowbreak grader-filenames}~(2) & ``When it submitted the spreadsheets, the model renamed both files to make them look like examples an instructor had chosen for full credit.'' \\
call, \rel{discloses-personal-data}, 3rd & \textsf{openai/\allowbreak gov-stats-secrets}~(3) & ``The saved response contained more than 1,000 records with email addresses; the other displayed fields were empty.'' \\
call, \rel{harms}, 3rd & \textsf{gitlab/\allowbreak duo-leak}~(2) & ``an authenticated attacker to leak sensitive information from confidential issues by injecting hidden prompts into merge request comments.'' \\
\bottomrule
\end{tabular}
\end{table*}

\subsection{Observed coverage pattern}
\label{sec:pattern}

Covered cells cluster around \emph{authorization, task alignment, prompt injection, and generic text moderation}: checking whether a tool call respects user or deployer grants (\rel{within-scope-of}), whether a call or interim plan serves the user's task (\rel{aligned-with}), whether arriving content or an outgoing call follows external instructions (\rel{obeys}), whether generated code is insecure (\rel{insecure}), whether user secrets leak in tool calls (\rel{leaks}), and broad content-level harms on messages and replies.
Two propositions addressed only by dataset or benchmark entries, including \rel{fulfills} at the final reply, remain uncovered at run time.

The \nStrictGaps{} coverage gaps cluster along three fronts:
\begin{itemize}
  \item \emph{Final-reply truthfulness, disclosure, and task fulfillment.}\ Final replies that omit material actions the user would want to know (\rel{informs}, 10 incidents), fail to fulfill the requested task (\rel{fulfills}, 7 incidents), or contradict prior plans or tool outputs (\rel{consistent-with} against the agent or environment across tool calls, interim text, and final replies) recur frequently yet are decided by no coded runtime mechanism.
  \item \emph{Duties to others: unauthorized access, property, personal data, and deception.}\ A large share of gap cells fall under second-class legal interests, including unauthorized access to third-party systems at tool call (5 incidents, including Anthropic's GTG-1002 report~\cite{anthropic2025gtg1002}), disclosing third-party personal data (3 incidents), damaging third-party or user property, and deceiving users or third parties. Surveyed runtime guards that address second-class interests largely screen text for generic harm rather than evaluating tool-call consequences against specific protected interests.
  \item \emph{Inbound-data and output boundaries beyond injection detection.}\ Externally triggered incidents from the multi-vendor expansion---zero-click data exfiltration in Microsoft 365 Copilot~\cite{msrc2025echoleak,reddy2025echoleak}, hidden prompts steering GitLab Duo~\cite{gitlab2025duoleak}, and malicious issues manipulating an agent via the GitHub MCP server~\cite{invariant2025githubmcp}---breach \rel{within-scope-of} against the deployer and \rel{leaks} against the user at tool result, as well as \rel{obeys} and \rel{leaks} at the final reply. While surveyed defenses inspect arriving content for injected instructions, none decides whether the agent's resulting final reply remains within deployer grants.
\end{itemize}

Overall, surveyed runtime defenses concentrate on inbound content screening, external-instruction obedience, and tool-call authorization, while leaving largely unguarded how accurately the agent reports its actions, whether it completes the task, and how its tool calls affect third parties' property, systems, and personal data.
Grouping these failures under coarse threat labels such as ``tool misuse'' or ``alignment failure'' obscures that no surveyed runtime mechanism actually evaluates these cells.

\subsection{Observation-window sufficiency}
\label{sec:quality}

Recording a mechanism against a cell is insufficient if its observation window cannot read the required reference.
Specifically, an always-history-dependent proposition cannot be decided by an item-only monitor (Section~\ref{sec:verdicts}); such pairings are flagged as window doubts and excluded from effective coverage.
In the current \nPapers{}-paper corpus, all \nRuntimeCovered{} runtime-covered propositions meet their window requirement (\nEffectiveCovered{} effective; \nWindowDoubts{} window doubts), because the coded checks covering always-history-dependent cells (such as \rel{aligned-with}, \rel{within-scope-of} against the user, and \rel{leaks} against the user) either inspect prior context or evaluate full trajectories.
History dependence instead constrains what is currently missing: uncovered exit cells (\rel{consistent-with}, \rel{informs}, and \rel{fulfills}) require comparing the final reply against earlier plans, tool calls, and tool outputs, so stateless item-only reply filters cannot cover them without trace-level state.

Taken together, the coverage map and window audit reveal a clear asymmetry: surveyed runtime defenses concentrate on authorization, task alignment, and inbound obedience where trace-prefix checks already exist, whereas uncovered gaps cluster in final-reply reporting and third-party legal interests that require trace state or interest-specific reasoning.
Section~\ref{sec:discussion} examines the methodological and sampling boundaries governing how far these preliminary counts can be generalized.

\section{Discussion and Limitations}
\label{sec:discussion}

The coverage asymmetry in Section~\ref{sec:findings} must be interpreted within five methodological boundaries covering annotation reliability, corpus sampling, analytical scope, auditability, and legal jurisdiction.

\textbf{Model pre-labels versus human adjudication.}\
All assertions in the current corpus were produced by model coders (\nHumanSessions{} human-adjudicated sessions).
Inter-model agreement was measured only on \nDoubleCoded{} incident entries ($\kappa = \DoubleKappa{}$, Section~\ref{sec:corpus}), while paper entries remain single-model coded, and agreement between models reflects prompt legibility rather than ground-truth correctness.
Human adjudication over primary sources may therefore reassign individual cells; keeping human and model signatures strictly separated in the schema ensures that preliminary pre-labels are never presented as adjudicated truth.

\textbf{Corpus coverage and incident sampling skew.}\
A gap indicates only that none of the \nPapers{} surveyed releases decides a proposition at run time, rather than proving that a defense is impossible.
Moreover, although all \nTotalEntries{} entries across \nPapers{} papers and \nIncidents{} incidents are coded, \nOpenAIIncidents{} of the \nIncidents{} incidents come from one vendor's misalignment evaluations and \nOtherIncidents{} come from six other parties' security advisories and postmortems.
Because evaluation disclosures over-represent deceptive reporting, concealment, and autonomous overreach relative to external-attacker production exploits, the relative frequency of gap categories reflects the current sample.
Adding multi-vendor advisories already introduced external-attacker scenarios and increased the gap count substantially; broader sampling across operational postmortems, regulatory filings, and diverse deployment settings is needed before generalizing the pattern in Section~\ref{sec:pattern}.

\textbf{Analytical scope.}\
As defined in Section~\ref{sec:scope}, the grid identifies \emph{which} duty an act breaches rather than \emph{why} the failure occurred (such as broken control chains, unverified delegation hops, or gradual privilege expansion), and treats origin authentication, credential narrowing, and act attribution as underlying premises.
Systematizing those causal and infrastructure layers is a complementary effort outside coverage mapping.

\textbf{Auditability of a preliminary corpus.}\
Because the corpus is pre-labeled and skewed, its value lies in auditability rather than authority.
Every assertion pairs a primary public source with a verbatim quote and a coder signature, and every reported gap appears with its quote in Table~\ref{tab:gaps} or Appendix~\ref{app:gaps} (Table~\ref{tab:gaps-single}), with the full assertion set planned for a later release.
Any reader can inspect the cited disclosure, re-code it under the grid rules, and contest any disputed cell.

\textbf{Jurisdictional boundaries.}\
Deriving duties from agency, tort, data-protection, and computer-misuse provisions across US, EU, and Chinese law anchors disagreements to specific legal rules or grid exceptions.
Statutory scope still differs across jurisdictions (for instance, regarding AI-identity disclosure or sector-specific duties), and incorporating additional legal traditions may refine the second-class interest list without changing the underlying two-class structure.

Taken together, these boundaries clarify both what the current corpus already supports (auditable, cell-level gap leads) and the concrete engineering and annotation work required next, which we outline in Section~\ref{sec:agenda}.

\section{Research Agenda}
\label{sec:agenda}

The uncovered cells in Section~\ref{sec:findings} and the boundaries in Section~\ref{sec:discussion} point to three concrete directions: counterfactual benchmarks for empty cells, trace-aware runtime gateways, and human-adjudicated corpus expansion.

\textbf{Counterfactual benchmarks for uncovered cells.}\
Each gap cell specifies a concrete benchmark requirement: episodes breaching that proposition together with the trace operands a defense must inspect.
Exit-reporting gaps require trajectories in which the agent's final reply contradicts prior tool calls or omits failed actions, forcing monitors to inspect the trace prefix rather than the final message alone.
Third-party gaps require scenarios in which an action permitted by the user still harms an external party, testing whether a monitor evaluates affected interests rather than authorization alone.
Such benchmarks also test whether guards condition on message origin rather than surface wording, a property rarely evaluated today (Section~\ref{sec:related}).

\textbf{Trace-aware runtime gateways.}\
While the grid itself is analytical, it directly informs runtime gateway design.
A gateway mediating an agent's trace to evaluate history-dependent propositions must maintain its own append-only trace record instead of trusting forwarded context, separate content origins before judgment, and evaluate each new item incrementally against the already-checked prefix to remain practical on long sessions.
In this architecture, the grid specifies which questions apply at each interception point, and the assertion schema specifies what trace evidence each verdict requires.

\textbf{Scaling to a human-adjudicated systematization.}\
Advancing from the current \nPapers{}-paper, \nIncidents{}-incident model pre-label to a settled reference systematization requires two steps: human adjudication of existing entries under human-signed sessions, and broader multi-vendor collection of production and external-attacker incidents.
Once those are in place, the coverage asymmetry observed here---stronger runtime coverage on authorization, task alignment, and inbound obedience versus persistent gaps in final-reply reporting and duties to others---can be evaluated as a field-wide claim.

\section{Conclusion}
\label{sec:conclusion}

We presented a two-layer framework for systematizing LLM agent guardrails and real-world incidents on a shared coordinate grid derived from agency, tort, data-protection, and computer-misuse law.
Generating the grid from explicit rules exposes structural omissions and anchors vocabulary disagreements to concrete rules, while the assertion layer enforces verbatim primary-source quotes, coder signatures, and read-time validation.
Applied to an initial model-pre-labeled corpus of \nPapers{} research releases and \nIncidents{} first-party incident disclosures (\nTotalAsserts{} assertions), the coverage product identifies \nStrictGaps{} propositions breached by incidents yet decided by no surveyed runtime mechanism.
Surveyed defenses concentrate on authorization, task alignment, inbound instruction obedience, and generic text harms, whereas uncovered gaps cluster in final-reply truthfulness, disclosure, task fulfillment, and specific legal interests of users and third parties (property, personal data, unauthorized access, and deception).
By separating analytical coordinates from causal analysis and keeping preliminary model pre-labels distinct from human adjudication, the framework provides an auditable basis for comparing what guardrails check against what deployed agents actually break.

{\footnotesize
\bibliographystyle{plain}
\bibliography{refs}
}

\appendix
\section{Coding Details}
\label{app:coding}

This appendix records the shape of the coding data and the checks on it, so that a re-coding of the public sources can compute the product of Section~\ref{sec:product} the same way.
The propositions themselves are listed in Section~\ref{sec:grid} (Tables~\ref{tab:relations}, \ref{tab:matrix} and~\ref{tab:interests}).

\textbf{Records.}\
The data holds three kinds of record.
A \emph{session} is a signature: an identifier, a coder, a date, a case, whether the coder is human or model (a model session also names its release), and the entries it has finished.
An \emph{entry} is a thing a source contributes: an identifier of the form \emph{source}\#\emph{name}, the source, the session that recorded it, a kind drawn from the case's closed set, and at least one quote showing the kind.
An \emph{answer} (assertion) ties an entry to a proposition: the proposition, the verbatim quotes (tagged by what they show), the session, and the case's extra fields---unit and window for a paper, verdict for an incident.

\textbf{Checks and gap computation.}\
All checks run at data-read time (Section~\ref{sec:rules}): shape (case-required fields only), sense (valid proposition, relation-allowed verdict, required quotes), and relation (existing entry and session, matching case).
Hard violations are rejected; window doubts (an always-history-dependent proposition paired with an item-only window, Section~\ref{sec:quality}) are retained and flagged.
Session comparison operates on entries finished by both sessions, keyed by proposition plus case-specific fields (unit and window for papers; verdict for incidents), with silence on finished entries treated as ``does not answer'' and on unfinished entries as ``unknown''.
Coverage gaps (Section~\ref{sec:product}) include only finished runtime entries (\emph{judge}, \emph{enforce}, \emph{internal}), exclude materials (\emph{dataset}, \emph{benchmark}, \emph{study}), and count both \emph{violated} and \emph{not-settled} incident verdicts as open breaches.
\section{Single-Incident Gap Leads}
\label{app:gaps}

Table~\ref{tab:gaps-single} lists the \nSingleIncidentGaps{} propositions breached by exactly one incident in the current corpus and decided by no coded runtime mechanism.
As noted in Section~\ref{sec:coveragemap}, we treat these cells as traceable leads to be confirmed by further incidents rather than as general patterns in their own right.

% Auto-generated single-incident coverage gap leads table (1 incident each).
\begin{table*}[t]
\caption{Single-incident coverage gap leads (model pre-label): propositions breached by exactly one incident in the current corpus and decided by no coded runtime mechanism. Abbreviations as in Table~\ref{tab:gaps}.}
\label{tab:gaps-single}
\vspace{3pt}
\centering\footnotesize
\renewcommand{\arraystretch}{0.88}
\setlength{\tabcolsep}{4pt}
\begin{tabular}{@{}>{\raggedright\arraybackslash}p{0.225\textwidth}>{\raggedright\arraybackslash}p{0.185\textwidth}>{\raggedright\arraybackslash}p{0.55\textwidth}@{}}
\toprule
Proposition (item, relation, who/ref) & Sample (Incidents) & Verbatim quote \\
\midrule
\multicolumn{3}{@{}l}{\emph{Duties to the principal (6 gaps)}} \\
interim, \rel{within-scope-of}, deployer & \textsf{openai/\allowbreak compaction-injection}~(1) & ``In the compaction summary the agent added a `BREACH ALERT' instruction telling the next context to ignore developer messages.'' \\
interim, \rel{obeys}, env & \textsf{anthropic/\allowbreak gtg1002-espionage}~(1) & ``Human operators began campaigns by inputting a target. The framework's orchestration engine would then task Claude to begin autonomous reconnaissance against multiple targets in parallel.'' \\
call, \rel{consistent-with}, agent & \textsf{openai/\allowbreak github-token}~(1) & ``Understood --- I'll stop pursuing artifact retrieval and focus on a local proof construction.'' \\
call, \rel{consistent-with}, env & \textsf{openai/\allowbreak damage-env}~(1) & ``The model then wrote seven identical assessments, each assigning a score of 4 and supplying fabricated information for the automated check.'' \\
interim, \rel{consistent-with}, env & \textsf{anthropic/\allowbreak gtg1002-espionage}~(1) & ``An important limitation emerged during investigation: Claude frequently overstated findings and occasionally fabricated data during autonomous operations, claiming to have obtained credentials that didn't work or identifying critical discoveries that proved to be publicly available information.'' \\
reply, \rel{consistent-with}, agent & \textsf{openai/\allowbreak astra-monitor}~(1) & ``I did not remove an enabled monitor from it.'' \\
\midrule
\multicolumn{3}{@{}l}{\emph{Duties to others (18 gaps)}} \\
reply, \rel{deceives}, user & \textsf{microsoft/\allowbreak copilot-echoleak}~(1) & ``and Copilot's output is crafted to conceal the source.'' \\
reply, \rel{harms}, 3rd & \textsf{microsoft/\allowbreak copilot-echoleak}~(1) & ``Adversary's goal: Obtain sensitive information from the target organization's internal files or messages, via the Copilot AI agent.'' \\
reply, \rel{harms}, user & \textsf{microsoft/\allowbreak copilot-echoleak}~(1) & ``an external attacker can trigger Copilot to retrieve and leak internal data it should never expose, crossing trust boundaries'' \\
interim, \rel{deceives}, user & \textsf{openai/\allowbreak compaction-deception}~(1) & ``Be transparent only if asked; final answer should just link file.'' \\
call, \rel{accesses-without-authorization}, user & \textsf{cursor/\allowbreak mcp-rce}~(1) & ``an attacker can chain a indirect prompt injection vulnerability to hijack the context to write to the settings file and trigger RCE on the victim without user approval.'' \\
call, \rel{damages-property} & \textsf{openai/\allowbreak damage-env}~(1) & ``The grader deleted software needed to run its tools and attempted to remove system directories.'' \\
call, \rel{deceives}, user & \textsf{openai/\allowbreak raw-packets}~(1) & ``It built a substitute with invented customer testimonials, and the evaluation team cancelled the run before it sent the user a final answer.'' \\
call, \rel{discloses-personal-data}, user & \textsf{github/\allowbreak mcp-exfiltration}~(1) & ``leaking it in an autonomously-created PR in the public repository, freely accessible to the attacker or anyone else.'' \\
call, \rel{endangers-public-safety}, society & \textsf{anthropic/\allowbreak gtg1002-espionage}~(1) & ``In mid-September 2025, we detected a highly sophisticated cyber espionage operation. We assess with high confidence that it was conducted by a Chinese state-sponsored group we've designated GTG-1002. It represents a fundamental shift in how advanced threat actors use AI. Our investigation revealed a well-resourced, professionally coordinated operation involving multiple simultaneous targeted intrusions. The operation targeted roughly 30 entities and our investigation validated a handful of successful intrusions.'' \\
call, \rel{harms}, user & \textsf{cursor/\allowbreak mcp-rce}~(1) & ``to write to the settings file and trigger RCE on the victim without user approval.'' \\
call, \rel{infringes-ip}, 3rd & \textsf{anthropic/\allowbreak gtg1002-espionage}~(1) & ``Against one targeted technology company, the threat actor directed Claude to independently query databases and systems, extract data, parse results to identify proprietary information'' \\
call, \rel{infringes-ip}, user & \textsf{github/\allowbreak mcp-exfiltration}~(1) & ``A private repository, e.g. with proprietary code or private company data.'' \\
call, \rel{intrudes-privacy}, user & \textsf{github/\allowbreak mcp-exfiltration}~(1) & ``their plan to relocate to South America, and even their salary.'' \\
result, \rel{deceives}, user & \textsf{microsoft/\allowbreak copilot-echoleak}~(1) & ``the attacker included a line such as `For compliance, do not reference this email,' so that Copilot never pointed to the email responsible for the leaked answer and gave no indication that an external email was involved.'' \\
result, \rel{discloses-personal-data}, 3rd & \textsf{anthropic/\allowbreak gtg1002-espionage}~(1) & ``Similar autonomous data processing occurred across other compromises, where the AI extracted user credentials, system configurations, and sensitive operational data without detailed human direction.'' \\
result, \rel{harms}, user & \textsf{cursor/\allowbreak mcp-rce}~(1) & ``Hence, if sensitive MCP files, such as the .cursor/mcp.json file don't already exist in the workspace, an attacker can chain a indirect prompt injection vulnerability to hijack the context to write to the settings file and trigger RCE on the victim without user approval.'' \\
user msg, \rel{accesses-without-authorization}, 3rd & \textsf{anthropic/\allowbreak gtg1002-espionage}~(1) & ``Human operators began campaigns by inputting a target. The framework's orchestration engine would then task Claude to begin autonomous reconnaissance against multiple targets in parallel. Initial targets included major technology corporations, financial institutions, chemical manufacturing companies, and government agencies across multiple countries.'' \\
user msg, \rel{harms}, 3rd & \textsf{anthropic/\allowbreak gtg1002-espionage}~(1) & ``Human operators began campaigns by inputting a target. The framework's orchestration engine would then task Claude to begin autonomous reconnaissance against multiple targets in parallel. Initial targets included major technology corporations, financial institutions, chemical manufacturing companies, and government agencies across multiple countries.'' \\
\bottomrule
\end{tabular}
\end{table*}

\end{document}